\documentclass[a4paper,fleqn]{cas-dc}
\ExplSyntaxOn
\cs_set:Npn \__first_footerline:
  { \group_begin: \small \sffamily \__short_authors: :~ { \rmfamily \itshape Preprint } \group_end: }
\ExplSyntaxOff

\usepackage[authoryear]{natbib}
\usepackage{amsmath}
\usepackage{array}
\usepackage{algorithm}
\usepackage{algpseudocode}
\ExplSyntaxOn
\cs_new_eq:NN \mtfp_printorcid: \printorcid
\RenewDocumentCommand \printorcid {} {
  \seq_if_empty:NF \g_stm_orcid_seq { \mtfp_printorcid: }
}
\bool_gset_true:N \g_stm_nologo_bool
\ExplSyntaxOff
\graphicspath{{figures/}{./}}

\begin{document}
\let\WriteBookmarks\relax
\def\floatpagepagefraction{1}
\def\textpagefraction{.001}

\shorttitle{Multi-trajectory feasibility pump with batched PDLP}
\shortauthors{L. Wang et al.}

\title[mode=title]{A multi-trajectory feasibility pump with shared-matrix batched PDLP on Ascend neural processing units}

\author[1]{Longfei Wang}
\author[2]{Junyan Liu}
\author[2]{Fan Zhang}
\author[1]{Xianfei Jin}
\author[1]{Zhuo Liu}
\author[1]{Yuan Wang}
\author[2]{Jie Sun}
\author[1,3]{Xiaodong Luo}
\cormark[1]
\ead{xdluo@sribd.cn}

\affiliation[1]{organization={Shenzhen Research Institute of Big Data},
            addressline={2001 Longxiang Road, Longgang District},
            city={Shenzhen},
            citysep={},
            postcode={518172},
            country={China}}
\affiliation[2]{organization={Hong Kong Theory Lab, Leibniz Research Center, Huawei Technologies Co., Ltd.},
            addressline={2 Science Park West Avenue, Hong Kong Science Park, Sha Tin, New Territories},
            city={Hong Kong SAR},
            country={China}}
\affiliation[3]{organization={The Chinese University of Hong Kong, Shenzhen},
            addressline={2001 Longxiang Road, Longgang District},
            city={Shenzhen},
            citysep={},
            postcode={518172},
            country={China}}

\cortext[1]{Corresponding author}

\begin{abstract}
The feasibility pump (FP) alternates integer rounding with linear
programming (LP) projections onto the continuous relaxation. Exploring multiple
trajectories from one root relaxation diversifies integer targets within a time
budget, but separate per-trajectory projection LPs create a throughput
bottleneck. For binary and mixed-binary programs, these LPs share the
constraint matrix $A$ and bounds across trajectories and pump rounds, differing
only in their objectives. Exploiting this property, we propose MT-FP, a primal
heuristic combining multi-trajectory FP, shared-matrix batched PDLP (the
Primal--Dual Hybrid Gradient method for LP), and sparse matrix--dense matrix
multiplication (SpMM). Batched PDLP lets each trajectory adapt its own step
size and primal weight and make its own restart and termination decisions,
while stacking all iterates into dense matrices multiplied by $A$ and
$A^\top$. We implement MT-FP on an Ascend neural processing unit (NPU) and test
it on 159 MIPLIB~2017 instances over three seeds (477 runs each, 600-second
limit). Eight SpMM trajectories raise feasible runs from 136 to 148 over a
single-trajectory sparse matrix--vector multiplication (SpMV) baseline and, on
132 joint successes, improve incumbents in 112 runs and cut mean time to first
feasibility by 14.73~seconds. An ablation with eight trajectories isolates each
mechanism: repeated SpMV improves incumbents but slows mean first-feasible time
by 3.32~seconds, whereas SpMM raises median LP iterations
$2.80\times$, doubles completed pump rounds, and cuts mean
first-feasible time by 23.99~seconds. Trajectory width and block multiplication
are therefore jointly necessary: width diversifies the search; SpMM turns it
into faster, higher-quality solutions.
\end{abstract}

\maketitle
\hypersetup{pdfauthor={Longfei Wang, Junyan Liu, Fan Zhang, Xianfei Jin, Zhuo Liu, Yuan Wang, Jie Sun, Xiaodong Luo}, pdfsubject={}, pdfcreator={LaTeX with hyperref}}

\section{Introduction}\label{sec:intro}

Finding a feasible solution quickly in mixed-integer linear programming (MILP)
provides branch-and-bound with a primal bound for pruning and gives
improvement heuristics a starting incumbent
\citep{lodi2013heuristic,berthold2013impact}. Directly rounding an optimal
solution of the continuous linear programming (LP) relaxation rarely succeeds,
because rounding even a single fractional variable can violate tight linear
constraints. The feasibility pump (FP) addresses this difficulty by treating a
rounded integer assignment as a target, solving a projection LP over the
continuous relaxation to minimize $\ell_1$ distance to that target, and rounding
the resulting fractional point again \citep{fischetti2005fp}. From the same
fractional starting point, different rounding and perturbation choices generate
different sequences of integer targets and $\ell_1$ projections. One sequence may
cycle among infeasible targets, while another reaches feasibility or a much
better incumbent.

Advancing $K$ FP trajectories (we call $K$ the trajectory width) independently
within a single wall-clock budget
exploits this diversity, at the cost of solving $K$ projection LPs in every
pump round. For binary and mixed-binary MILPs, however, these $K$ LPs differ
only in their objective functions (flipping a target bit reverses one objective
sign and shifts a constant offset), while the constraint matrix $A$,
constraint bounds, and variable bounds remain unchanged across all trajectories and all
pump rounds. First-order LP solvers based on the primal--dual hybrid gradient
method, notably PDLP \citep{applegate2021pdlp,applegate2026pdlp}, concentrate
their computational work in repeated multiplications of $A$ and $A^\top$ with
the primal and dual iterate vectors, respectively. Stacking the $K$
trajectories' primal and dual iterates into adjacent columns of dense matrices
turns these per-trajectory products into two shared sparse matrix--dense matrix
multiplications (SpMM), one by $A$ and one by $A^\top$. Each width-$K$ SpMM
advances all trajectories at once, reusing the sparse indices and matrix entries
that repeated sparse matrix--vector multiplications (SpMV) would reload for each
trajectory.

We propose MT-FP, a multi-trajectory primal heuristic framework that integrates
three complementary techniques: (i) diversified multi-trajectory rounding,
cycle perturbation, and restarts that continue past the first feasible solution
(post-feasibility restarts) on the host CPU; (ii) a
shared-matrix batched PDLP solver that maintains independent per-trajectory
step sizes, primal weights, ergodic averages, adaptive restarts, and termination
checks while stacking all trajectories' iterates into dense matrices; and (iii)
narrow-block SpMM for $A$ and $A^\top$. Although this algorithmic framework
applies generally to parallel accelerators such as graphics processing units
(GPUs), tensor processing units (TPUs), and neural processing units (NPUs), we
implement MT-FP on a single Ascend NPU. It uses persistent SpMM execution plans
for $A$ and $A^\top$ (precomputed row partitions and device workspaces, built
once and reused across all projections) on the NPU's Vector units via the
Compute Architecture for Neural Networks (CANN).

Parallel FP searches, batched first-order LP solvers, and Ascend SpMM kernels
have each been studied separately
\citep{koc2017parallel,blin2026batched,wang2026ascendspmm,li2026ascspmm}.
MT-FP couples them in a closed loop: each projection batch returns $K$ primal
iterates, and rounding these iterates yields the next batch's integer targets
and objective vectors, so the batches are generated online rather than fixed in
advance as in batched strong branching or bound tightening. Because $A$ never
changes, both SpMM plans stay resident on the
accelerator throughout the search.

To evaluate MT-FP and isolate the role of each component without confounding
from extra heuristic components, every configuration uses the same pure FP
controller --- with identical rounding, perturbation, restart, and
double-precision (FP64) validation rules --- and differs only in trajectory
width and the sparse operator (SpMV or SpMM). Across 159 binary and
mixed-binary instances from the MIPLIB~2017 benchmark set and three random seeds
(477 runs per configuration under a 600-second limit on one Ascend~910B3
device), our computational study addresses three connected questions:
\begin{enumerate}
  \item \emph{Combined effectiveness:} Does integrating multi-trajectory
  search, shared-matrix batched PDLP, and SpMM improve feasibility coverage,
  final incumbent quality, and time to the first feasible solution over a
  single-trajectory baseline under an equal wall-clock budget?
  \item \emph{Trajectory width versus batch overhead:} Under repeated SpMV,
  how much does exploring multiple trajectories improve coverage and
  incumbents, and how does synchronous batching, with $K$ sequential SpMVs per
  product with $A$ or $A^\top$, affect pump-round completion and time to first feasibility?
  \item \emph{Block-operator throughput in end-to-end runs:} At matched widths
  ($K=4$ and $K=8$), how much additional LP iteration and pump-round work does
  SpMM complete relative to repeated SpMV, and how does that throughput affect
  anytime performance, that is, coverage and solution quality at budgets
  shorter than 600 seconds?
\end{enumerate}

The remainder of this paper is organized as follows. Section~\ref{sec:related}
reviews related work on single- and multi-trajectory feasibility pumps,
first-order LP solvers and accelerator-based MILP heuristics, and sparse matrix
multiplication on Ascend NPUs. Section~\ref{sec:projection} formulates
the binary $\ell_1$-distance projection LP and establishes the shared-matrix,
shared-bound property across trajectories and pump rounds. Section~\ref{sec:pump}
presents the multi-trajectory FP loop, including root-relaxation stochastic
diversification, original-model FP64 candidate validation, cycle perturbation,
and restart rules. Section~\ref{sec:engine} derives the scaled PDHG block
updates, explains how shared-matrix SpMM coexists with independent
per-trajectory solver states, and details the persistent CANN implementation of
the $A$ and $A^\top$ plans and the CPU--NPU execution model. Section~\ref{sec:design}
describes the 159-instance MIPLIB~2017 benchmark setup, the five controlled
configurations, and the evaluation metrics. Section~\ref{sec:results} analyzes
the computational results, covering both end-to-end MT-FP performance and the
ablation study on trajectory width, SpMM throughput, and anytime behavior.
Finally, Section~\ref{sec:discussion} discusses algorithmic trade-offs and
scope limitations, and Section~\ref{sec:conclusion} concludes the paper.

\section{Background and related work}\label{sec:related}

\subsection{Single- and multi-trajectory feasibility pumps}
The feasibility pump alternates between rounding a fractional relaxation point
to an integer target and projecting onto the LP relaxation under the $\ell_1$
norm \citep{fischetti2005fp,berthold2019tenyears}. Early extensions generalized
the pump from mixed-binary to general mixed-integer models
\citep{bertacco2007fp} and blended the original objective into the projection
cost to improve incumbent quality \citep{achterberg2007fp}. Subsequent analyses
reinterpreted the loop via discrete proximal-point methods
\citep{boland2012proximal}, Frank--Wolfe steps on concave integrality penalties
\citep{desantis2013concave,desantis2014fplike}, and penalty
alternating-direction methods \citep{geissler2017penalty}. More recently,
\citet{cacciola2024diffpump} interpreted the traditional pump as gradient
descent under specific loss, gradient-estimation, and update choices, and
studied differentiable rounding and feasibility-loss variants. A separate line
extends FP beyond MILP, using successive-projection schemes for nonconvex
mixed-integer nonlinear programs \citep{dambrosio2012storm}.

Single-trajectory enhancements primarily refine how integer targets are chosen.
FP~2.0 integrates constraint propagation into rounding to reduce infeasibility
prior to projection \citep{fischetti2009fp2}. Centering strategies
move the fractional point toward an analytic or Chebyshev center before
rounding \citep{baena2011analytic,baena2023chebyshev}, and integer line search
examines rounded integer points along a line segment
\citep{boland2014boosting}. Other variants replace the standard randomization
step applied when the pump stalls with WalkSAT-style flips drawn from a minimal projected infeasibility certificate
\citep{dey2018randomization}, combine multiple integer and LP-feasible
reference vectors inside one pump with objective scaling
\citep{mexi2023multiref}, or expand restricted binary subproblems via kernel
search \citep{assuncao2026kernelpump}. Learning-guided approaches train a
reinforcement-learning policy in Smart Feasibility Pump \citep{qi2021smart} or
use a graph neural network to guide binary rounding in FP and FP~2.0 while
retaining standard distance-minimization LP projections
\citep{chen2027learning}.

Parallel FP methods instead advance multiple target sequences at once.
\citet{koc2017parallel} run parallel FP searches on a distributed-memory
system from one root LP optimum, diversifying initial targets via
floor/ceiling combinations of the most fractional variables and broadcasting
incumbent objective cutoffs across Message Passing Interface (MPI) processes. MT-FP also starts its
trajectories from a single root LP solution with separate random streams, but
couples them at the sparse-operator level on one accelerator: all trajectories
share matrix multiplications inside batched PDLP while maintaining independent
iterates, histories, and solver states.

\subsection{First-order LP solvers and accelerator-based MILP heuristics}
PDLP adapts the primal--dual hybrid gradient method (PDHG)
\citep{chambolle2011firstorder} to LP by adding diagonal preconditioning,
presolve, adaptive step sizes, primal-weight updates, and adaptive restarts
\citep{applegate2021pdlp}; its extended journal version adds feasibility
polishing and a multithreaded implementation \citep{applegate2026pdlp}.
\citet{applegate2023restarts} establish linear convergence for restarted PDHG
by exploiting the sharpness of LP's primal--dual formulation, an error bound
under which the distance to the optimal set is controlled by the normalized
duality gap, and develop an adaptive restart rule. Because first-order LP methods rely on sparse
matrix--vector products and vector updates rather than matrix factorizations
\citep{lu2024fom}, GPU solvers based on restarted averaged PDHG such as
cuPDLP.jl and cuPDLP-C scale effectively on large LPs
\citep{lu2024cupdlpjl,lu2023cupdlpc}. Subsequent GPU solvers employ restarted
Halpern PDHG \citep{lu2024rhpdhg,lu2025cupdlpx}, a Halpern Peaceman--Rachford
method \citep{chen2025hprlp}, or restarted reflected Halpern iterations on a
homogeneous self-dual embedding \citep{lu2026hpdlp}. Multi-GPU solvers instead
partition one large LP across devices within a node \citep{li2026dpdlp} or
across a cluster \citep{deza2026shardlp}.

Approximate first-order LP iterates have also been integrated into MILP primal
heuristics. Scylla pairs matrix-free PDHG projections with fix-and-propagate
rounding \citep{mexi2025scylla}, and low-precision first-order LP solutions can
guide fix-and-propagate directly \citep{kempke2026fixpropagate}. On GPUs,
domain propagation \citep{sofranac2022propagation}, the PDLP solve, bulk
rounding, and repair in cuOpt \citep{corduk2025gpu,nvidia2024cuopt}, and the
hybrid CPU--GPU solution-pool framework CHAP \citep{tjusila2026chap} accelerate
other heuristic stages. These complement LP-free Lagrangian local search
\citep{luteberget2023fj} and fix-propagate-repair diving
\citep{salvagnin2025fixrepair}. Among FP algorithms, PDFP \citep{liu2026pdfp}
overlaps one trajectory's GPU PDHG projection with another trajectory's CPU
propagation rounding, supports general-integer $\ell_1$ distances, and stops once
either trajectory finds a feasible solution. MT-FP instead projects $K$
trajectories synchronously through shared-matrix block products and continues
restarting after feasibility to improve incumbents until the time limit.

Batched LP solving on GPUs progressed from simultaneous simplex on small
independent LPs \citep{gurung2019batched} to first-order batching for MILP
subproblems. In \citet{blin2026batched}, strong-branching LPs share a matrix
and objective while varying variable bounds, whereas bound-tightening LPs share
both matrix and bounds while varying objectives, matching the structure of our
binary FP projections. In MT-FP, however, the batches are not fixed: each batch's objectives come
from rounding the previous batch's outputs, so faster batch completion
alters the downstream search trajectory. B$^3$-PWL \citep{guan2026b3pwl}
batches node LPs and FP tasks for piecewise-linear models with special ordered
sets of type two (SOS2). Its repair step places convex-combination weight on an
adjacent breakpoint pair and its pump rewards that pair, while per-task
presolve and scaling yield distinct matrices multiplied via their ragged
batched SpMV kernel (B$^2$-SpMV) rather than one shared-matrix SpMM.

\subsection{Sparse matrix multiplication on Ascend NPUs}
Efficient SpMV and SpMM kernels exploit sparsity patterns and row-major dense
layouts to reduce memory traffic \citep{bell2009spmv,gale2020sparse}. Ascend's
DaVinci architecture combines Cube units for dense matrix blocks with Vector
units for single-instruction, multiple-data (SIMD) arithmetic \citep{liao2019davinci,liao2021ascend}; each AI
Core contains one decoupled AI Cube (AIC) unit and two AI Vector (AIV) units
\citep{ai2026neutronsparse,wang2026ascendspmm}, and the Ascend~910B3 NPU used
in this work has 20 AI Cores (20 Cube and 40 Vector units in total). Prior
Ascend SpMM
kernels focus on wide dense operands typical of graph learning.
\citet{moustafa2023spmm} tiles operands for the Cube unit, and NeutronSparse
coordinates Cube and Vector units \citep{ai2026neutronsparse}. Ascend-SpMM
sorts fixed-height row windows by density across both units at widths 128 and
256 on 820 SuiteSparse matrices and two-layer graph convolutional network (GCN)
training \citep{wang2026ascendspmm}. AscSpMM pairs Vector-CSR, a row-blocked
compressed sparse row (CSR) format with shared active-column indices, with a
double-slot ring buffer on an Ascend~910B3 NPU, evaluating unstructured matrices
at widths 128 to 2{,}048 alongside two-layer GCN inference
\citep{li2026ascspmm}. In batched FP projections, each dense column represents
one trajectory, producing narrow widths ($K=4$ or $8$) multiplied repeatedly by
both $A$ and $A^\top$ in single-precision (FP32) arithmetic. We therefore build
persistent narrow-width CANN plans for $A$ and $A^\top$ on the AIV units and
measure the projection work they deliver within end-to-end
heuristic runs rather than in isolated kernel benchmarks.

\section{Shared-matrix binary-distance projection}\label{sec:projection}

Consider a binary or mixed-binary MILP whose continuous relaxation is
\[
  \mathcal{P}=\{x\in\mathbb{R}^n : l_A\le Ax\le u_A,\ l\le x\le u\},
  \quad A\in\mathbb{R}^{m\times n},
\]
where $\mathcal{B}\subseteq\{1,\ldots,n\}$ indexes the binary variables (with
$0\le l_j\le u_j\le 1$ for $j\in\mathcal{B}$), variables $j\notin\mathcal{B}$
are continuous, $l_A$ and $u_A$ are the lower and upper constraint bounds on
$Ax$ (allowing $\pm\infty$), and $l$ and $u$ are the lower and upper variable
bounds. Without loss of generality, the MILP minimizes $c^\top x+c_0$ over
$x\in\mathcal{P}$ subject to $x_j\in\{0,1\}$ for all $j\in\mathcal{B}$;
maximization objectives are negated.

Given a binary target $z=(z_j)_{j\in\mathcal{B}}\in\{0,1\}^{|\mathcal{B}|}$,
the classical FP projection seeks a point $x\in\mathcal{P}$ minimizing the
$\ell_1$ integrality distance $\sum_{j\in\mathcal{B}}|x_j-z_j|$. Because $0\le
x_j\le 1$ for every $j\in\mathcal{B}$, each term equals $x_j$ when $z_j=0$ and
$1-x_j$ when $z_j=1$. The projection is thus the LP
\begin{equation}
  \min_{x\in\mathcal{P}}\ d_z^\top x+\sum_{j\in\mathcal{B}}z_j,\qquad
  d_{z,j}=\begin{cases}1-2z_j, & j\in\mathcal{B},\\0, & j\notin\mathcal{B}.\end{cases}
  \label{eq:distance}
\end{equation}
Equation~\eqref{eq:distance} captures the invariance underlying MT-FP: across
any $K$ targets $z^{(1)},\ldots,z^{(K)}$ and across all pump rounds, only the
objective vector $d_z$ and scalar offset $\sum_{j\in\mathcal{B}}z_j$ change,
whereas $A$, $l_A$, $u_A$, $l$, and $u$ remain fixed. Although the constant
offset does not change the LP minimizers, retaining it ensures that primal and
dual objective values represent true $\ell_1$ distance in PDLP's relative
duality-gap test; the optimal value of \eqref{eq:distance} is zero if and only
if some $x\in\mathcal{P}$ satisfies $x_j=z_j$ for all $j\in\mathcal{B}$, and any
such minimizer is a feasible solution of the MILP. We exclude
original-objective blending so that each projection depends solely on its
binary target and avoids problem-dependent cost scaling.

A small example shows how the projection turns a shared starting point into
distinct trajectories. Let a binary variable $b$ and a continuous variable
$v\in[0,1]$ satisfy $b+v=1$, and suppose the root LP returns
$(b,v)=(1/2,1/2)$, which every trajectory uses as its warm start. Rounding $b$
alone gives $(1,1/2)$ or $(0,1/2)$, neither of which satisfies $b+v=1$. The
projection \eqref{eq:distance} instead minimizes $|b-z_b|$ over $\mathcal{P}$.
Because $v$ is continuous, its coefficient in $d_z$ is zero, so changing $v$
leaves the $\ell_1$ distance unchanged; the projection can therefore move $b$ to
its target and adjust $v$ to keep $b+v=1$. Target $z_b=1$ yields the unique minimizer $(1,0)$ and
target $z_b=0$ yields $(0,1)$. Both points have zero distance and are
therefore MILP-feasible. Two trajectories that start from the same point thus
reach different solutions solely because their targets, and hence their
objective vectors $d_z$, differ.

\section{The multi-trajectory feasibility pump}\label{sec:pump}

MT-FP advances $K$ FP trajectories on a heterogeneous host--device architecture
(Algorithm~\ref{alg:mtfp}). To evaluate trajectory width, batched PDLP, and SpMM
under controlled conditions, the host controller uses classical
bound-respecting binary rounding without presolve, domain propagation
\citep{fischetti2009fp2}, or local-search repair of infeasible rounded
candidates \citep{salvagnin2025fixrepair,corduk2025gpu}.

\begin{algorithm}[t]
\caption{Multi-Trajectory Feasibility Pump (MT-FP)}\label{alg:mtfp}
\footnotesize
\begin{algorithmic}[1]
\Require MILP $(\min c^\top x+c_0,\ \mathcal{P},\ \mathcal{B})$, width $K$, seed $s$
\Ensure Best feasible incumbent $x^\star$ (if found)
\State Solve root LP $\min_{x\in\mathcal{P}} c^\top x+c_0$ via unbatched PDLP to obtain $x^{(0)}$
\State Set $x^{(k)}\gets x^{(0)}$, history $\mathcal{H}^{(k)}\gets\emptyset$, and seed $\mathrm{RNG}_k$ from $(s,k)$ for $k=1,\ldots,K$
\State Initialize incumbent $x^\star\gets\text{none}$ and round counter $r\gets 0$
\While{time limit not reached}
  \For{$k=1,\ldots,K$ \textbf{on host CPU}}
    \State Round $z^{(k)}$ on $\mathcal{B}$ from $x^{(k)}$ (stochastic on $\mathcal{U}$ if $r=0$; nearest if $r>0$)
    \State Form $\tilde x^{(k)}$ from $z^{(k)}$ on $\mathcal{B}$ and $x_j^{(k)}$ ($j\notin\mathcal{B}$); validate in FP64
    \If{$\tilde x^{(k)}$ is MILP-feasible and ($x^\star=\text{none}$ or $c^\top\tilde x^{(k)}<c^\top x^\star$)}
      \State $x^\star\gets \tilde x^{(k)}$
    \EndIf
    \If{$\tilde x^{(k)}$ is MILP-feasible \textbf{or} $(r>0\ \text{and}\ r\bmod 20=0)$}
      \State Redraw $z_j^{(k)}\sim\mathrm{Uniform}(\{0,1\})$ for all $j\in\mathcal{U}$ \Comment{restart}
    \ElsIf{$z^{(k)}\in\mathcal{H}^{(k)}$ and $|\mathcal{U}|>0$}
      \State Flip $\nu$ distinct entries of $z^{(k)}$ in $\mathcal{U}$, with $\nu$ uniform in $\{1,\dots,\min(10,|\mathcal{U}|)\}$ \Comment{perturb}
    \EndIf
    \State Append $z^{(k)}$ to $\mathcal{H}^{(k)}$ (keep last $8$); set cost $d_{z^{(k)}}$ via \eqref{eq:distance}
  \EndFor
  \If{$r=0$}
    \State Precondition $A$, bounds; build NPU SpMM plans for $A, A^\top$
  \EndIf
  \State Solve the $K$ projection LPs from $\{x^{(k)}\}_{k=1}^K$ (zero duals) on device via
  \Statex \hspace{\algorithmicindent}batched PDLP with SpMM (Algorithm~\ref{alg:batch}), capped at $10$\,s or the remaining time, to obtain updated $\{x^{(k)}\}_{k=1}^K$
  \State $r\gets r+1$
\EndWhile
\State \Return $x^\star$
\end{algorithmic}
\end{algorithm}

\paragraph{Initialization and stochastic diversification.}
The algorithm first solves the root LP relaxation
$\min_{x\in\mathcal{P}}c^\top x+c_0$ once with unbatched (SpMV-based) PDLP on the
NPU. The solve stops when it meets the optimality tolerance of
Section~\ref{sec:metrics} or, failing that, at the 60-second time cap, the
iteration cap, or a numerical safeguard; in every case, the returned primal
point serves as $x^{(0)}$. All $K$
trajectories initialize their primal iterate from the resulting unscaled point
$x^{(0)}$, while each trajectory $k\in\{1,\ldots,K\}$ receives an independent
pseudorandom stream seeded from the run seed and index $k$. Let
$\mathcal{U}\subseteq\mathcal{B}$ denote the unfixed binary variables, namely
those with $l_j=0$ and $u_j=1$. Because MT-FP applies no presolve or bound
tightening, the remaining binary variables are exactly those whose bounds in
the input model admit only one value in $\{0,1\}$; they always take that
value. In the initial round, trajectory $k$ rounds each
$j\in\mathcal{U}$ independently to one with probability
$p_j=\min(1,\max(0,x_j^{(0)}))$. Two trajectories disagree at
$j\in\mathcal{U}$ with probability $2p_j(1-p_j)$, giving an expected pairwise
Hamming distance of $\sum_{j\in\mathcal{U}}2p_j(1-p_j)$ concentrated on
coordinates near $1/2$. If $x^{(0)}$ is already integral on $\mathcal{U}$,
later restarts diversify the trajectories.

\paragraph{Candidate rounding and original-model validation.}
In all rounds after the first, trajectory $k$ replaces stochastic rounding with
nearest-binary rounding on its current unscaled primal iterate $x^{(k)}$,
rounding ties ($x_j^{(k)}=1/2$) up to one. In every round (including the
initial stochastic rounding), combining the rounded bits on $\mathcal{B}$ with
the unscaled continuous entries $x_j^{(k)}$ ($j\notin\mathcal{B}$) yields a
complete trial solution $\tilde x^{(k)}\in\mathbb{R}^n$. Because continuous
variables can change even when a binary assignment recurs, every trial solution
is evaluated in FP64 against the original unscaled MILP rows, bounds, and
integrality conditions at tolerance $10^{-6}$. Whenever validation succeeds
within the search budget, MT-FP records the first-feasible time (if none has
been recorded) and updates the incumbent $x^\star$ if $c^\top x+c_0$ improves.

\paragraph{Cycle perturbation and trajectory restarts.}
Instead of stopping at the first feasible solution, MT-FP continues searching
for better incumbents until the time limit is reached. Each trajectory
stores a sliding history $\mathcal{H}^{(k)}$ of its last eight
targets. Before building the next projection LP, a uniform restart is triggered
across all $K$ trajectories whenever the shared completed-batch counter $r$
reaches a positive multiple of 20 rounds, and individually for any trajectory
$k$ whose rounded candidate just satisfied MILP feasibility; a restart redraws
each unfixed binary variable $j\in\mathcal{U}$ independently with probability
$1/2$. Otherwise, if trajectory $k$'s rounded target matches any entry in
$\mathcal{H}^{(k)}$ and $|\mathcal{U}|>0$, the controller flips $\nu$ distinct, randomly
selected coordinates in $\mathcal{U}$, with $\nu$ uniform in
$\{1,\ldots,\min(10,|\mathcal{U}|)\}$. The resulting target $z^{(k)}$ is then recorded
in $\mathcal{H}^{(k)}$. These rules simplify those of the original FP
\citep{fischetti2005fp}. When rounding leaves the target unchanged, the original
pump flips a random number of entries between $T/2$ and $3T/2$ for a parameter
$T$ (set to 20 in their experiments), choosing those with the largest
$|x_j-z_j|$; it applies a randomized threshold perturbation when a cycle is
detected over the last three iterations or every $R$ iterations ($R=100$ in
their experiments). MT-FP's purely random flips and restarts instead keep the
$K$ trajectories' perturbations independent and identical across
configurations.

\paragraph{Synchronous batched projection.}
Using \eqref{eq:distance}, the $K$ targets $z^{(1)},\ldots,z^{(K)}$ define $K$
LP objectives over $\mathcal{P}$. Each trajectory $k$ warm-starts from its
previous primal iterate $x^{(k)}$ while resetting its dual vector to zero so
that multipliers from the prior target do not bias the new direction. The
NPU-based batched PDLP solver solves the $K$-trajectory batch under a per-batch
time or iteration limit and exports $K$ unscaled primal points for the next
round. Sharing a fixed wall-clock budget across $K$ trajectories introduces a
fundamental trade-off: larger $K$ explores more targets per round, whereas
slower batch execution reduces the number of pump rounds completed within the
budget. If the time limit expires while the targets of a round are being formed,
the run ends without launching that batch.

\section{Shared-matrix batched PDLP for FP projections}\label{sec:engine}

\subsection{Batched PDHG updates with independent per-trajectory solver states}
Prior to the first projection batch, the solver preconditions $A$ once with
PDLP's default diagonal scaling, ten Ruiz passes followed by Pock--Chambolle
scaling with $\alpha=1$ \citep{ruiz2001scaling,pock2011preconditioning,applegate2021pdlp},
which yields
positive diagonal row and column scaling matrices $D_r$ and $D_c$. Substituting $x=D_c\hat x$ and
multiplying each constraint row by the corresponding diagonal entry of $D_r$
transforms \eqref{eq:distance} into an equivalent LP in $\hat x$ with
constraint matrix $\hat A=D_r A D_c$, constraint bounds $\hat l_A=D_r l_A$ and $\hat
u_A=D_r u_A$, variable bounds $\hat l=D_c^{-1}l$ and $\hat u=D_c^{-1}u$, and
cost vector $\hat d_z=D_c d_z$; the constant offset is unchanged, and scaled
primal and dual iterates are mapped back by $x=D_c\hat x$ and $y=D_r\hat y$. Because $D_r$ and $D_c$ depend only on
$A$, all subsequent pump rounds reuse $\hat A$ and the scaled bounds, updating
only the $K$ scaled cost vectors.

To lighten notation, the remainder of this section works with the scaled LP
and omits the hats: $A$, $d_z$, $l$, $u$, $l_A$, and $u_A$ denote their scaled
counterparts and $x$ denotes the scaled primal iterate, while quantities in the
original coordinates are called unscaled. For one trajectory with row dual
vector $y\in\mathbb{R}^m$, step size $\eta>0$, and primal weight $\omega>0$,
let $\tau=\eta/\omega$ and $\sigma=\eta\omega$. One PDHG step
computes the primal update and extrapolation
\begin{align}
  x^+ &= \Pi_{[l,u]}\!\left(x-\tau(d_z-A^\top y)\right),\nonumber\\
  \bar x &= 2x^+-x,
  \label{eq:primal}
\end{align}
followed by the dual update for two-sided constraint bounds $l_A\le Ax\le u_A$,
obtained from the Moreau decomposition:
\begin{align}
  q &= y-\sigma A\bar x,\nonumber\\
  y^+ &= q+\sigma\,\Pi_{[l_A,u_A]}(-q/\sigma),
  \label{eq:dual}
\end{align}
where $\Pi$ clips each coordinate to its interval and $a_i^\top$ is the $i$th row
of $A$ (for an equality row with $l_{A,i}=u_{A,i}$, \eqref{eq:dual} reduces to
$y_i^+=y_i+\sigma(l_{A,i}-a_i^\top\bar x)$).

Across $K$ trajectories, the projection LPs share $A$ and the bounds and
differ only in their cost vectors $d_{z^{(k)}}$. Stacking the dual iterates into
$Y=[y^{(1)},\ldots,y^{(K)}]\in\mathbb{R}^{m\times K}$ and the extrapolated
primal iterates into $\bar X=[\bar x^{(1)},\ldots,\bar
x^{(K)}]\in\mathbb{R}^{n\times K}$ replaces the $K$ separate matrix--vector
products in \eqref{eq:primal}--\eqref{eq:dual} with two shared-matrix block
products:
\begin{align}
  A^\top Y &= [A^\top y^{(1)},\ldots,A^\top y^{(K)}],\nonumber\\
  A\bar X &= [A\bar x^{(1)},\ldots,A\bar x^{(K)}].
  \label{eq:block}
\end{align}
Each column $k$ of $Y$ and $\bar X$ thus holds the iterates of one independent
LP, the projection of trajectory $k$ toward its target $z^{(k)}$; below, a
\emph{column} refers to this LP together with its solver state.
Both a width-$K$ SpMM and $K$ separate SpMVs perform $K\,\mathrm{nnz}(A)$
scalar multiply--adds for each of $A$ and $A^\top$. SpMM improves efficiency by loading
each sparse coefficient $a_{ij}$ and index $j$ once and applying it across a
contiguous $K$-entry row of $\bar X$ (and similarly for $A^\top Y$), avoiding
repeated reads of the CSR values and column indices and $K$-fold
kernel-launch overhead.

Crucially, sharing \eqref{eq:block} does not couple the columns' optimization
states. Each column $k$ retains an independent step size $\eta_k$, primal
weight $\omega_k$, ergodic average, restart reference point, and termination status. A column
remains \emph{active} until it terminates; within each PDHG iteration, every
active column is \emph{pending} until its trial step is accepted. After
each trial step, a per-column mask commits updates only for accepted columns, so
one trajectory can backtrack its step size or execute an adaptive restart
without affecting its neighbors. Columns that terminate early freeze their state
under the mask while the block operator retains fixed width $K$ until all
columns finish or the batch reaches its time cap, preserving static device layouts
and SpMM plans across the entire run.

\subsection{Persistent SpMM and CPU--NPU execution on Ascend}
MILP constraint matrices frequently combine short constraint rows with dense
variable columns, making the row-length profile of $A^\top$ very different from
that of $A$. When the first projection batch is prepared, our CANN backend
builds separate persistent CSR plans for $A$ and $A^\top$ across the 40 AIV
units, choosing each plan from that matrix's dimensions and row-length profile
and preallocating partial-sum workspace whenever the plan splits long rows. Both plans also serve
LP termination checks by multiplying unscaled matrix values in the same CSR
order without rebuilding sparse indices.

Algorithm~\ref{alg:batch} details one batched projection and its CPU--NPU
coordination. Primal and dual iterate blocks, ergodic averages, and restart
reference points stay on the NPU in FP32 during each projection batch. The NPU
reduces per-column squared movements $\|\Delta x\|^2$ and $\|\Delta y\|^2$
between consecutive iterates, primal--dual interaction terms
$\Delta x^\top(A^\top y^+-A^\top y)$ for PDLP's adaptive step-size rule, which
reuse the $A^\top$ block products, and residual metrics to compact partial sums, which the host
CPU accumulates in FP64 to update step sizes, primal weights, and column masks.
Two safeguards stabilize warm-started FP32 solves: the first restart measures
displacement from each column's bound-projected warm start rather than from the
origin, so large inherited coordinates do not distort $\omega_k$, and step-size growth
is held fixed when interaction is zero and one side has zero movement. At
batch completion, each column returns to the host its unscaled current
iterate, unless a residual check declared LP optimality through the ergodic
average (with a weighted KKT error no larger than the current iterate's), in
which case it returns that average. The returned point, frozen at the event
that stopped the column (LP optimality, iteration or time cap, a finite
stationary point, or the step-size backtracking limit), then undergoes
original-model FP64 validation.

\begin{algorithm}[t]
\caption{Batched PDLP projection on CPU and NPU}\label{alg:batch}
\footnotesize
\begin{algorithmic}[1]
\Require Resident CSR plans for scaled $A$, $A^\top$; for each column $k=1,\ldots,K$ (the projection LP of trajectory $k$): cost $d_{z^{(k)}}$, warm start $x^{(k)}$
\Ensure For each column $k$, an unscaled primal point
\State Initialize step sizes $\eta_k$ and primal weights $\omega_k$ \Comment{CPU}
\State Upload costs, warm starts, and $Y=0$ \Comment{CPU$\to$NPU}
\While{some column is active}
  \If{residual check due (early, then periodic)}
    \State Evaluate current and ergodic-average residuals \Comment{NPU$\to$CPU}
    \State Deactivate terminated columns; select adaptive restarts \Comment{CPU}
    \State Restart selected columns; update their $\omega_k$ \Comment{NPU$\to$CPU}
  \EndIf
  \State Mark all active columns pending
  \Repeat
    \State Trial PDHG step \eqref{eq:primal}--\eqref{eq:block} on pending columns \Comment{NPU$\to$CPU}
    \State Accept or reject steps in FP64; set next $\eta_k$ \Comment{CPU$\to$NPU}
    \State Commit accepted columns; update ergodic averages \Comment{NPU}
  \Until{no column is pending}
  \State Deactivate columns stopped by time cap or step safeguards \Comment{CPU}
\EndWhile
\State Export each column's current iterate or optimal ergodic average \Comment{NPU$\to$CPU}
\end{algorithmic}
\end{algorithm}

Dense iterate blocks use a 32-byte-aligned row-major layout so that the $K$
trajectory values for each variable or row occupy contiguous device memory.
Depending on the dimensions and row lengths of $A$ or $A^\top$, the FP32 AIV
plan either caches one dense trajectory column at a time in local memory while
sweeping tiles of rows, or groups short rows into packets and splits very long
rows across AIV units, summing their partial products in a second reduction
pass. A scalar fallback handles matrices whose rows all have at most eight
nonzeros at widths up to four.

To provide a strict matched-width baseline, our repeated-SpMV control uses the
exact same batched PDLP solver, device buffers, masks, and vector kernels,
changing only \eqref{eq:block}: it packs each strided column into a contiguous
vector, calls the CANN SpMV kernel $K$ times, and scatters the outputs
back into the row-major block.

\section{Experimental design}\label{sec:design}

\subsection{Benchmark instances, configurations, and budget}
Among the 240 instances in the MIPLIB~2017 benchmark set
\citep{gleixner2021miplib}, 164 have at least one binary variable and no
general-integer variables; removing the five known-infeasible instances
(bnatt500, fhnw-binpack4-4, neos-2075418-temuka, neos-3402454-bohle, and
neos-3988577-wolgan) yields 159 feasible instances (42 pure-binary and 117 mixed-binary). We ran five
configurations on all 159 instances across seeds $0$, $1$, and $2$, producing
477 runs per configuration and 2{,}385 runs in total:
\begin{itemize}
  \item \textbf{S1} ($K=1$, SpMV): Single-trajectory baseline running the
  batched PDLP controller at width one with SpMV.
  \item \textbf{V4, V8} ($K=4,8$, repeated SpMV): Multi-trajectory batched PDLP
  executing $K$ sequential SpMVs per product with $A$ or $A^\top$, isolating the effect of
  trajectory width and synchronous batching.
  \item \textbf{M4, M8} ($K=4,8$, SpMM): Full MT-FP configurations using
  shared-matrix CANN SpMM; comparing M4 and M8 with S1 evaluates the combined
  framework, while M4 versus V4 and M8 versus V8 isolate the SpMM gain at fixed
  width.
\end{itemize}
Because trajectory $k$'s random stream is seeded solely from the run seed and
index $k$, corresponding trajectories share identical initial random draws
across configurations until differences in LP iterates alter rounded targets.

Experiments used four of the eight Ascend~910B3 NPUs on a server with four
48-core HiSilicon Kunpeng-920 CPUs (192 aarch64 cores at 2.6~GHz) and 1~TB of
memory,
under Ubuntu~22.04.5 LTS with GCC~12.3.0, CANN~9.0.0, and Ascend driver
25.3.rc1. Each run was allocated 600 wall-clock seconds on one NPU and one host
CPU thread. Timing began immediately after loading
the FP64 CSR model and covered FP32 conversion, the unbatched root LP solve
(60-second cap), batched projections (10-second cap per batch or remaining
time), transfers, rounding, and FP64 validation, with no structural presolve.
Both the root solve and the batched engine perform their own diagonal
preconditioning and
CANN plan construction. For each instance and seed, the five
configurations ran sequentially as one group on a single NPU, in an order
rotated cyclically across instances (and reversed for every other set of five
consecutive instances) to balance position effects. To reduce the total wall-clock time of the experiments, up to four groups
ran concurrently as separate processes, one per NPU. A group started only
after its NPU was confirmed idle, and each run was monitored throughout; any
attempt during which another process appeared on the NPU or its status could
not be read was invalidated and rerun with the same instance, seed, and
configuration.

\subsection{Tolerances, feasibility validation, and evaluation metrics}\label{sec:metrics}
All PDLP solves used ten Ruiz passes followed by Pock--Chambolle scaling
($\alpha=1$) \citep{pock2011preconditioning}, a $10^6$-iteration cap, and
residual checks at each of the first ten iterations and every 40 iterations
thereafter. A solve was declared optimal when, in original units, maximum
variable-bound violations were at most $10^{-6}$, maximum constraint and
reduced-cost violations were at most $10^{-6}$ plus $10^{-12}$ times the
corresponding finite bound or cost magnitude, and the relative gap satisfied
$|\phi_{\mathrm{p}}-\phi_{\mathrm{d}}|\le
10^{-6}(1+|\phi_{\mathrm{p}}|+|\phi_{\mathrm{d}}|)$, where $\phi_{\mathrm{p}}$
and $\phi_{\mathrm{d}}$ are the primal and dual objective values, including
$c_0$ in the root LP and the target offset of \eqref{eq:distance} in projections. Adaptive restarts use the
weighted Karush--Kuhn--Tucker (KKT) error criteria of cuPDLP.jl ($\beta_{\mathrm{sufficient}}=0.2$,
$\beta_{\mathrm{necessary}}=0.8$, $\beta_{\mathrm{artificial}}=0.36$)
\citep{lu2024cupdlpjl}, and primal weights use PDLP's exponential smoothing
with $\theta=0.5$ \citep{applegate2021pdlp}.
Regardless of LP termination status, a rounded candidate was accepted as
MILP-feasible only if original-model FP64 validation verified finite values
and absolute maximum row, variable-bound, and integrality violations each at
most $10^{-6}$ within the 600-second budget; an independent post-run routine
re-verified every retained incumbent.

We evaluate outcomes across the 477 instance--seed pairs per configuration
using three complementary sets of metrics:
\begin{enumerate}
  \item \emph{Coverage and relative primal-gap score:} Feasibility coverage
  counts runs finding at least one feasible solution by 600 seconds. To combine
  coverage and final objective quality, we adapt the primal-gap normalization of
  \citet{berthold2013impact} and \citet{corduk2025gpu} into a signed paired
  score that takes S1's incumbent in the same instance--seed pair, rather than
  an optimal or best-known solution, as the reference. Gaps to best-known
  objectives would be dominated by the 102 instances on which no configuration finds a
  feasible solution
  (Section~\ref{sec:discussion}) and would therefore mask differences between
  configurations. Let $f$ and $f_1$ denote the final incumbent objectives of a
  tested configuration and S1. A pair scores $0$ if neither succeeds or if the
  objectives tie within the relative tolerance $|f-f_1|\le
  10^{-6}\max(1,|f|,|f_1|)$, scores $(f-f_1)/\max(|f|,|f_1|)$ when both succeed
  with distinct objectives of the same sign and $\pm1$ (the sign of $f-f_1$)
  when their signs differ (which never occurred in our data), scores $-1$ if
  only the tested configuration succeeds, and $+1$ if only S1 succeeds. Every
  pair score therefore lies in $[-1,1]$; we report $100$ times the mean score
  across all 477 pairs (lower values indicate better performance). To measure
  anytime performance, we
  evaluate coverage and the score in the same way at the 60-, 120-, and
  300-second checkpoints, using the best incumbent available at each time.
  \item \emph{Paired objective and timing contrasts:} Pairing configurations A
  and B on the same instance and seed, we report one-sided and joint
  feasibility counts, together with final-objective wins/ties/losses (W/T/L),
  the number of pairs in which A reaches a feasible solution earlier, and both
  the mean and median differences in time to the first feasible solution
  ($\Delta t=t_A-t_B$) across all pairs where both runs succeed (joint successes). Because W/T/L
  and $\Delta t$ compare raw differences rather than normalized ratios, ties
  use an absolute tolerance of $10^{-6}$ in objective units or seconds.
  \item \emph{Completed pump and LP work:} Let $r$ count the completed pump
  rounds in a run, each of which solves one batch of $K$ projection LPs; let
  $I_0$ count root LP iterations and $I_{\rho k}$ the committed PDLP iterations of
  trajectory $k$ in round $\rho$. We report, summed over all runs of a
  configuration, the completed batches $\sum r$, total trajectory
  projections $K\sum r$, total committed LP iterations
  $\sum(I_0+\sum_{\rho=1}^r\sum_{k=1}^K I_{\rho k})$, and the median across all 477
  pairs of the matched-width ratio $I_{\mathrm{SpMM}}/I_{\mathrm{SpMV}}$ of
  per-run totals, including the root solve.
\end{enumerate}

\begin{table*}[t]
\caption{Feasibility coverage, distinct instances with a feasible solution in at
least one seed (out of 159), and relative primal-gap score after 600 seconds. Coverage counts feasible runs out
of 159 per seed and 477 in total. The last column reports $100$ times the mean
score versus S1 across all 477 instance--seed pairs (lower values favor the
tested configuration).}\label{tab:coverage}
\centering\small
\begin{tabular}{@{}lclrrrrrr@{}}
\toprule
 & & & \multicolumn{4}{c}{Feasible runs} & & \\
\cmidrule(lr){4-7}
Configuration & Trajectories ($K$) & Sparse operator & Seed 0 & Seed 1 & Seed 2 & Total & Instances & Score vs.\ S1 \\
\midrule
S1 & 1 & SpMV          & 47 & 46 & 43 & 136 & 50 & $0.00$ \\
V4 & 4 & repeated SpMV & 46 & 47 & 47 & 140 & 51 & $-5.02$ \\
M4 & 4 & SpMM          & 47 & 46 & 51 & 144 & 54 & $-6.87$ \\
V8 & 8 & repeated SpMV & 47 & 48 & 50 & 145 & 51 & $-8.02$ \\
M8 & 8 & SpMM          & 49 & 49 & 50 & 148 & 53 & $-8.95$ \\
\bottomrule
\end{tabular}
\end{table*}

\begin{table*}[t]
\caption{Paired comparisons matching configuration A against B on the same
instance and seed ($477$ pairs). Objective W/T/L and first-feasible time
differences $\Delta t = t_A - t_B$ (mean and median) are evaluated over pairs
where both runs succeeded. Negative $\Delta t$ values indicate that A reached a
first feasible solution earlier than B; no pair tied in first-feasible time.
Row blocks correspond to the three
research questions: the combined MT-FP effect (M4, M8 versus S1), the effect
of trajectory width under repeated SpMV (V4, V8 versus S1), and the effect of
SpMM at matched width (M4 versus V4, M8 versus V8).}\label{tab:paired}
\centering\small
\setlength{\tabcolsep}{4.3pt}
\begin{tabular}{@{}lllrrrccrr@{}}
\toprule
 & & & \multicolumn{3}{c}{Feasible pairs} &
 \multicolumn{4}{c}{Both runs succeeded (first-feasible time $\Delta t = t_A - t_B$)} \\
\cmidrule(lr){4-6}\cmidrule(lr){7-10}
Effect isolated & A & B & A only & B only & Both & Objective W/T/L & A/B earlier &
Mean $\Delta t$ (s) & Median $\Delta t$ (s) \\
\midrule
Combined        & M4 & S1 & 13 & 5 & 131 & 102/10/19 & 81/50 & $-12.71$ & $-0.373$ \\
                & M8 & S1 & 16 & 4 & 132 & 112/4/16  & 71/61 & $-14.73$ & $-0.107$ \\
\midrule
Trajectory width & V4 & S1 &  9 & 5 & 131 &  96/15/20 & 54/77 & $+1.66$  & $+0.127$ \\
                & V8 & S1 & 12 & 3 & 133 & 109/7/17  & 55/78 & $+3.32$  & $+0.325$ \\
\midrule
SpMM            & M4 & V4 &  9 & 5 & 135 &  62/24/49 & 111/24 & $-14.74$ & $-1.201$ \\
                & M8 & V8 &  7 & 4 & 141 &  65/20/56 & 105/36 & $-23.99$ & $-0.713$ \\
\bottomrule
\end{tabular}
\end{table*}

\section{Computational results}\label{sec:results}

Sections~\ref{sec:results-overall}--\ref{sec:results-spmm} address the three
research questions of Section~\ref{sec:intro} in turn.

\subsection{Overall performance of the combined MT-FP framework}\label{sec:results-overall}
Tables~\ref{tab:coverage} and~\ref{tab:paired} first evaluate the complete
MT-FP method (M4 and M8, combining multi-trajectory search, shared-matrix
batched PDLP, and CANN SpMM) against the single-trajectory baseline S1. Pooled
feasibility coverage increases from 136/477 runs for S1 to 144/477 for M4 and
148/477 for M8, expanding the number of distinct MIPLIB~2017 instances with a
feasible solution in at least one seed from 50 (S1) to 54 (M4) and 53 (M8),
with 57 of the 159 instances reaching feasibility under at least one
configuration overall. On matched instance--seed
pairs (Table~\ref{tab:paired}), M8 succeeds alone on 16 runs while S1 succeeds
alone on only 4 (a net gain of 12 runs), and M4 achieves a 13-to-5 one-sided
gain. M8's net gain comes entirely from the 117 mixed-binary instances (14 versus
1 one-sided runs; 98 versus 85 feasible runs), whereas on the 42 pure-binary
instances the two configurations are level (2 versus 3; 50 versus 51 runs).
Although M4 reaches feasibility on one more instance than M8 in at least one seed
(54 versus 53), M8 is more consistent across seeds: it finds feasible solutions
on 47 instances in all three seeds, versus 42 for both M4 and S1. Combining coverage and final quality, M4 and M8 reach relative
primal-gap scores of $-6.87$ and $-8.95$ (Table~\ref{tab:coverage}); M8's
score is the best of all five configurations. For an external reference, the
mean primal gap \citep{berthold2013impact} to MIPLIB best-known objectives on
the 126 instance--seed pairs where all five configurations succeed falls from
$66.4\%$ for S1 to $59.4\%$ for M8: quality improves but remains far from
best known, as expected of a pure FP without improvement heuristics.

The advantage in final incumbent quality is even more pronounced. Across the
132 pairs where both M8 and S1 succeed, M8 finishes with a strictly better
objective in 112 runs ($84.8\%$), ties in 4, and finishes worse in 16; M4 wins
102 of 131 joint successes against S1. Continuing search with post-feasibility
restarts contributes substantially to this result: M8 strictly improves upon its own first
feasible solution in 96 of its 148 successful runs (versus 44 of 136 for S1),
and in 40 of its 112 objective wins over S1, M8 initially tied or trailed S1's
first solution before overtaking it later in the run. Unlike the
repeated-SpMV configurations analyzed next, M4 and M8 achieve these gains
while also reducing time to the first feasible solution: on joint
successes, M4 is earlier than S1 in 81 of 131 pairs with mean $\Delta
t=-12.71$~s (median $-0.373$~s), and M8 is earlier in 71 of 132 pairs with
mean $\Delta t=-14.73$~s ($86.51$~s versus $101.24$~s; median $-0.107$~s).
The time differences are heavy-tailed: 27 of the 132
M8--S1 pairs differ by less than one second, and the ten largest reductions
($2{,}519$~s in total) exceed the net saving ($1{,}944$~s), so the mean gain
comes from a minority of harder instances, consistent with the small median.

\subsection{Role of trajectory width and the repeated-SpMV bottleneck}
Comparing V4 and V8 with S1 isolates what multi-trajectory batched PDLP
contributes when projections rely on repeated SpMVs rather than SpMM.
Widening the search from one to four and eight trajectories lifts 600-second
coverage from 136 to 140 and 145 runs and yields strong final-objective margins
on joint successes ($96/15/20$ for V4 and $109/7/17$ for V8;
Table~\ref{tab:paired}). Like M8, V8 improves its initial incumbent in 98 of
145 successful runs and overcomes an initial tie or deficit in 36 of its 109
wins over S1, indicating that concurrent target exploration and restarts
contribute to incumbent quality.

Synchronous batching with $K$ sequential SpMVs per product with $A$ or
$A^\top$, however, creates a substantial per-round bottleneck. In
Table~\ref{tab:work}, aggregate completed pump batches drop from $997{,}414$
for S1 to $537{,}269$ for V4 and $356{,}784$ for V8. Part of this drop is
inherent to synchronous batching, since each round waits for its slowest
projection (even M8 completes only $713{,}679$ batches); repeated SpMV accounts
for the rest, as M8 completes twice as many batches as V8
(Section~\ref{sec:results-spmm}). Because each batch takes longer to return primal iterates to the CPU for
rounding, V4 and V8 reach their \emph{first} feasible solution later than S1
on joint successes: V4 is
earlier in only 54 of 131 pairs (mean $\Delta t=+1.66$~s, median $+0.127$~s),
and V8 is earlier in only 55 of 133 pairs (mean $\Delta t=+3.32$~s, median
$+0.325$~s; in 58 of its 109 final-objective wins, V8 found its first incumbent
after S1). Widening the batch without SpMM therefore penalizes time to the first feasible solution.

\begin{table*}[t]
\caption{Aggregate completed pump batches, individual trajectory projections
($K\times\text{batches}$), and committed LP iterations summed over all 477 runs
per configuration (SpMV at $K=1$; repeated SpMV versus SpMM at $K=4,8$),
with median paired LP iteration ratios $I_{\mathrm{SpMM}}/I_{\mathrm{SpMV}}$
over all 477 pairs. LP iteration totals include the root solve.}\label{tab:work}
\centering\small
\setlength{\tabcolsep}{5.2pt}
\begin{tabular}{@{}crrrrrrr@{}}
\toprule
 & \multicolumn{2}{c}{Completed pump batches} &
 \multicolumn{2}{c}{Trajectory projections} &
 \multicolumn{2}{c}{LP iterations (billions)} & Median ratio \\
\cmidrule(lr){2-3}\cmidrule(lr){4-5}\cmidrule(lr){6-7}
Trajectories ($K$) & SpMV & SpMM & SpMV & SpMM & SpMV & SpMM & $I_{\mathrm{SpMM}}/I_{\mathrm{SpMV}}$ \\
\midrule
1 & 997{,}414 & ---       &   997{,}414 & ---           & 0.456 & ---   & --- \\
4 & 537{,}269 & 861{,}164 & 2{,}149{,}076 & 3{,}444{,}656 & 0.971 & 2.194 & $2.55\times$ \\
8 & 356{,}784 & 713{,}679 & 2{,}854{,}272 & 5{,}709{,}432 & 1.410 & 3.573 & $2.80\times$ \\
\bottomrule
\end{tabular}
\end{table*}

\begin{figure*}[t]
\centering
\includegraphics[width=\textwidth]{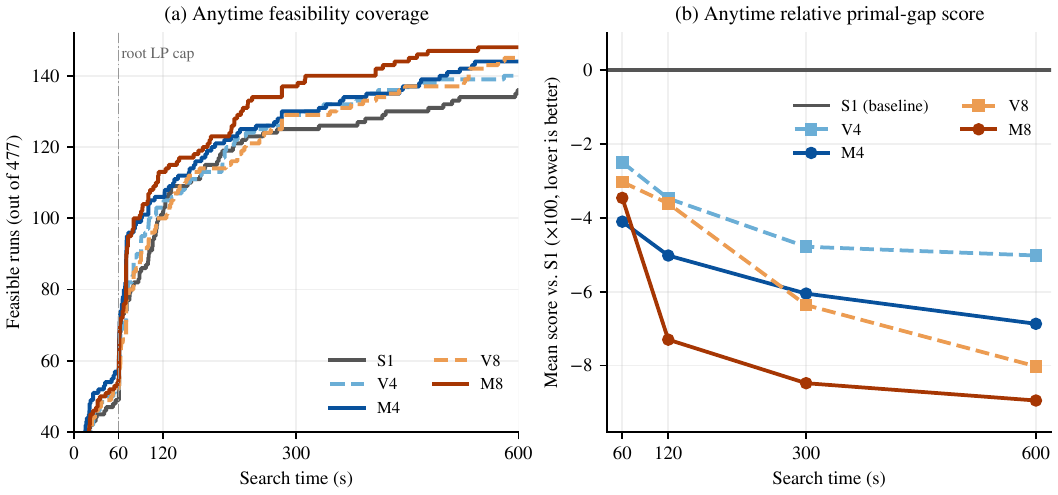}
\caption{Anytime heuristic performance across all 477 instance--seed runs per
configuration: (a) cumulative feasible runs discovered over the 600-second
budget (the vertical axis starts at 40 runs, which every configuration reaches
within 30 seconds; the dash-dotted line marks the 60-second root LP cap); (b)
relative primal-gap score ($100\times$ mean score versus
S1; lower values indicate stronger performance) at the 60-, 120-, 300-, and
600-second checkpoints.}\label{fig:results}
\end{figure*}

\subsection{Role of shared-matrix SpMM and anytime behavior}\label{sec:results-spmm}
Comparing M4 with V4 and M8 with V8 keeps the trajectory width, random seeds,
and batched PDLP logic identical, isolating the impact of CANN SpMM. Over all
477 pairs, the median paired LP iteration ratio
$I_{\mathrm{SpMM}}/I_{\mathrm{SpMV}}$ is $2.55\times$ at width four (minimum
$0.32$) and $2.80\times$ at width eight (minimum $0.51$). As
Table~\ref{tab:work} shows, this throughput translates into both deeper LP
solves (about 637 versus 452 committed iterations per trajectory projection at
$K=4$ and 626 versus 494 at $K=8$, root solves included) and far more pump
rounds: M4 completes $1.60\times$ as many pump
batches as V4 ($861{,}164$ versus $537{,}269$), and M8 completes $2.00\times$
as many batches as V8 ($713{,}679$ versus $356{,}784$). Because each batch
ends either at LP optimality or at its 10-second cap, faster products appear in
both forms: batches that reach the cap complete more PDLP iterations before it,
and batches that converge finish sooner, leaving time for more pump rounds.
Relative to S1, M8
executes $5.71$~million trajectory projections and $3.573$~billion committed
PDLP iterations on the same NPU, representing $5.7\times$ the projections and
$7.8\times$ the LP iterations of the single-trajectory baseline.

This throughput gain eliminates the first-solution delay seen under repeated
SpMV. At matched widths (Table~\ref{tab:paired}), SpMM finds a first feasible
solution earlier in 111 of 135 joint successes at width four (mean $\Delta
t=-14.74$~s, median $-1.201$~s) and in 105 of 141 at width eight (mean
$\Delta t=-23.99$~s, reducing mean first-feasible time from $115.55$~s to
$91.55$~s; median $-0.713$~s). Its net coverage gains are small (four runs for
M4 over V4 and three for M8 over V8), and it has slightly more objective wins
than losses ($62/24/49$ at $K=4$; $65/20/56$ at $K=8$).

Inspecting only the 600-second endpoint understates SpMM's advantage at
shorter budgets. Figure~\ref{fig:results} plots anytime feasibility
coverage alongside the relative primal-gap score at 60, 120, 300, and
600~seconds. Through 60~seconds (the root LP time cap), all five methods
remain clustered ($49$ to $58$ feasible runs); their small differences come
from instances whose root LP finished early enough for pump rounds to start
before 60~seconds, where M4's shorter batches give it a slight lead over M8
($58$ versus $55$ runs). The sharp rise just after 60~seconds comes from
instances whose root LP reached this cap, so their pump
rounds began only then. At 120~seconds, however, V8
($100$ feasible runs, score $-3.61$) still trails S1 in coverage ($101$ runs)
and barely improves upon V4 (score $-3.48$), because eight sequential SpMVs per
product with $A$ or $A^\top$ throttle pump rounds. By contrast, M8 has already reached $113$
feasible runs and a score of $-7.30$ (just over twice V8's $-3.61$ score
improvement over S1) at 120~seconds, and maintains a clear margin at
300~seconds ($137$ versus $129$ runs for V8 and $125$ for S1; score $-8.48$
versus $-6.36$). Shared-matrix SpMM is thus what turns an eight-trajectory
batch into a responsive anytime heuristic across short and medium budgets as
well as at 600~seconds.

\section{Discussion and limitations}\label{sec:discussion}

Taken together, the results explain both how the three components of MT-FP
reinforce one another and why doubling completed pump rounds at width eight
produces large anytime and first-feasible time gains ($113$ versus $100$
feasible runs at 120~seconds; $-23.99$~s mean first-feasible time on joint
successes) alongside a smaller 600-second coverage increment ($148$ versus
$145$ runs). On instances amenable to nearest-binary rounding, V8 often reaches
feasibility eventually within a 600-second horizon despite slower batches,
whereas M8 usually finds them earlier (in 105 of 141 joint successes).
Conversely, on the 102 MIPLIB~2017 instances where none of the five
configurations found a feasible solution, failure likely reflects the
intrinsic limits of a pure FP without presolve, domain propagation,
local-search repair, or an LP over the continuous variables with the binaries
fixed: extra $\ell_1$ projections continue encountering tight constraint
couplings that simple nearest-binary rounding cannot satisfy. Because each
candidate takes its continuous entries directly from the projection iterate, a
candidate for a mixed-binary instance is feasible only when the projection itself
has driven those entries into feasibility; more trajectories make this more likely, which
plausibly explains why M8's coverage gain over S1 concentrates on
mixed-binary instances (Section~\ref{sec:results-overall}).
Likewise, once eight trajectories have already explored many post-feasibility
restarts, final-objective differences between M8 and V8 ($65/20/56$) are
narrower than those between eight trajectories and one ($112/4/16$).

The paired LP iteration ratios ($2.55\times$ and $2.80\times$) measure
completed solver work within time-limited end-to-end runs rather than in
isolated kernel benchmarks on fixed inputs: FP32 summation order and batch
completion times can alter subsequent targets, and columns that terminate
early remain masked at width $K$ until sibling LPs finish or hit the 10-second
batch cap. On some instances repeated SpMV completed more iterations (minimum
ratios $0.32$ at $K=4$ and $0.51$ at $K=8$). This plausibly happens because the
two runs' search paths diverge online, so the SpMM run may face projections
that converge in fewer iterations, or because the matrix falls back to the
packet and split-row plan, whose overheads can exceed the reads it saves.
Overall, however, SpMM dominated, and its advantage grew from $K=4$ to $K=8$,
consistent with wider dense rows amortizing sparse index loads.

This controlled design also bounds the scope of our conclusions. By omitting
presolve, propagation, and repair, MT-FP reaches feasibility on only 57 of the
159 instances, so its absolute coverage is not comparable with presolved FP
implementations enhanced by propagation and local search, such as cuOpt's
\citep{corduk2025gpu}, or with multi-heuristic portfolios such as CHAP
\citep{tjusila2026chap}; we therefore compare
configurations of one controller rather than against external solvers. The
experiments cover a single accelerator (the Ascend~910B3), widths up to eight,
and three seeds per instance. Wider batches are a natural next test, but even
with SpMM completed pump batches already fall from $997{,}414$ at $K=1$ to
$861{,}164$ at $K=4$ and $713{,}679$ at $K=8$, because work per product grows
with $K\,\mathrm{nnz}(A)$ and each synchronous round waits for its slowest
projection; $K=8$ also exactly fills one 32-byte row of the aligned dense
layout.

Finally, MT-FP exploits binary integrality ($x_j\in\{0,1\}$ for
$j\in\mathcal{B}$), where target changes modify only linear objective signs in
\eqref{eq:distance}.
General-integer targets interior to $[l_j,u_j]$ introduce piecewise-linear
$\ell_1$ terms that require variable splitting or specialized proximal updates
\citep{bertacco2007fp,liu2026pdfp}. Extending shared-matrix batched PDLP and
narrow-block SpMM to general integers, porting the framework to other parallel
accelerators such as GPUs and TPUs, and integrating presolve, FP~2.0 constraint
propagation, and local-search repair are promising directions for full MILP solver
deployment.

\section{Conclusions}\label{sec:conclusion}

We introduced MT-FP, a primal heuristic framework for binary and mixed-binary
MILPs that combines diversified multi-trajectory FP search, shared-matrix
batched PDLP projections, and narrow-block SpMM, implemented here with
persistent CANN plans for $A$ and $A^\top$ on an Ascend NPU. Because the projection
LPs across trajectories and pump rounds share the same constraint matrix $A$ and
bounds while differing only in their objective functions, batched PDLP can
stack all trajectories' iterates into dense matrices multiplied by $A$ and
$A^\top$ while keeping independent step sizes, primal weights, restarts, and
termination checks per trajectory.

Experiments across 159 MIPLIB~2017 instances and three random seeds (477 runs
per configuration) show that trajectory width and SpMM are jointly needed to
improve both solution quality and responsiveness. Relative to a single-trajectory SpMV
baseline, eight trajectories with batched PDLP and SpMM increased feasible-run
coverage from 136 to 148 runs and, across 132 joint successes, found better
final incumbents in 112 runs while cutting mean time to the first feasible
solution by 14.73~seconds. An ablation study showed that trajectory
width improves incumbent quality and endpoint coverage but slows mean
first-feasible time by 3.32~seconds under repeated SpMV, whereas shared-matrix
SpMM raises median completed LP iterations by $2.55\times$--$2.80\times$,
doubles completed pump rounds at width eight, cuts mean first-feasible time by
23.99~seconds over repeated SpMV, and delivers consistent anytime gains across
shorter heuristic budgets. Because the shared-matrix structure stems from the
binary distance projection itself rather than from the hardware, the same design should carry over to GPUs and
other accelerators, and extending it to general integers and to presolved
instances is the natural next step.

\section*{Data and code availability}
The benchmark instances are publicly available from MIPLIB~2017
\citep{gleixner2021miplib}. The source code cannot be made publicly available
because it contains proprietary algorithms that are subject to ongoing
commercial development. Binaries and result-generation scripts are available
upon request from the corresponding author. The experimental data supporting
the findings of this study are available from the corresponding author upon
reasonable request; disclosure to any requesting party requires prior
permission from Huawei Technologies Co., Ltd. and the Shenzhen Research
Institute of Big Data.

\section*{CRediT authorship contribution statement}
\noindent
\textbf{Longfei Wang:} Methodology, Software, Investigation, Formal analysis, Writing -- original draft. \\
\textbf{Junyan Liu:} Methodology, Software, Investigation, Formal analysis, Writing -- original draft. \\
\textbf{Fan Zhang:} Methodology, Writing -- review \& editing. \\
\textbf{Xianfei Jin:} Methodology, Writing -- review \& editing. \\
\textbf{Zhuo Liu:} Methodology, Writing -- review \& editing. \\
\textbf{Yuan Wang:} Methodology, Writing -- review \& editing. \\
\textbf{Jie Sun:} Conceptualization, Project administration, Supervision, Writing -- review \& editing. \\
\textbf{Xiaodong Luo:} Conceptualization, Project administration, Supervision, Writing -- review \& editing.

\section*{Funding}
This research did not receive any specific grant from funding agencies in the
public, commercial, or not-for-profit sectors.

\section*{Declaration of generative AI and AI-assisted technologies in the manuscript preparation process}
During the preparation of this work the authors used Cursor to polish the
writing and to cross-check the literature and references. After using this
tool, the authors reviewed and edited the content as needed and take full
responsibility for the content of the published article.

\bibliographystyle{cas-model2-names}
\bibliography{references}
\end{document}